\documentclass[conference]{IEEEtran}
\IEEEoverridecommandlockouts
\usepackage{cite}
\usepackage{amsmath,amssymb,amsfonts}
\usepackage{mathtools}
\usepackage{comment}
\usepackage{graphicx}
\usepackage{textcomp}
\usepackage{acronym}
\usepackage{url}
\usepackage{float}
\usepackage{amsmath}
\usepackage{diagbox}
\usepackage{amssymb}
\usepackage{enumitem}
\newcommand{\code}[1]{\texttt{#1}}
\usepackage[ruled,vlined,linesnumbered]{algorithm2e}

\usepackage{xcolor}
\usepackage{tikz}
\usepackage{pifont}
\usetikzlibrary{arrows.meta,calc}
\usepackage[hidelinks]{hyperref} %
\def\BibTeX{{\rm B\kern-.05em{\sc i\kern-.025em b}\kern-.08em
    T\kern-.1667em\lower.7ex\hbox{E}\kern-.125emX}}

\newcommand\copyrighttext{%
    \footnotesize \textcopyright\,2026 IEEE. Personal use of this material is permitted.
    Permission from IEEE must be obtained for all other uses, in any current or future
    media, including reprinting/republishing this material for advertising or promotional
    purposes, creating new collective works, for resale or redistribution to servers or
    lists, or reuse of any copyrighted component of this work in other works.}
\newcommand\copyrightnotice{%
    \begin{tikzpicture}[remember picture,overlay]
        \node[anchor=south,yshift=10pt] at (current page.south) {\fbox{\parbox{\dimexpr\textwidth-\fboxsep-\fboxrule\relax}{\copyrighttext}}};
    \end{tikzpicture}%
}

\hypersetup{pdfcreator={}, pdfproducer={}}
    
\begin{document}
\bstctlcite{IEEEexample:BSTcontrol}

\title{Offloading Scientific Workflow Jobs Across Multi-Cluster Environments via Prediction-Based Makespan Simulation}

\author{
    \IEEEauthorblockN{Niklas Fomin\IEEEauthorrefmark{1}, Jonathan Bader\IEEEauthorrefmark{1}, Leon Uwe Schaeffer\IEEEauthorrefmark{1}, Diellza Sherifi and Odej Kao}

    \IEEEauthorblockA{
        Technische Universität Berlin, Germany\\
        \{fomin, jonathan.bader, diellza.sherifi, o.kao\}@tu-berlin.de, leonschaeffer@me.com\\
    }

}

\IEEEpubid{\makebox[\columnwidth]{*equal contribution\hfill} \hspace{\columnsep}\makebox[\columnwidth]{ }}

\maketitle
\copyrightnotice

\begin{abstract}
Scientific workflows require substantial computational resources, while scientists expect their results to be available in short turnaround times. 
As such workloads can exceed the capacity of a single compute cluster, offloading jobs across multiple clusters can alleviate resource constraints and shorten execution time while controlling cost. 

We propose an offloading heuristic that runs prior to execution and computes job placement in two prediction steps. First, a regression model trained on historical executions predicts job runtimes. Second, a workflow simulation predicts the makespan until a user-defined time-to-result is met, by iteratively offloading jobs based on their runtime or input data size.

We implement our method as SOU, an extension of the Snakemake workflow management system, and evaluate it with two real-world bioinformatics workflows.

Our evaluation shows that SOU accurately simulates workflow makespan across clusters with an average error of 5.9\%. As a result, workflows meet their time constraints in almost every case at 40.6\% lower cost than naive offloading.

\end{abstract}


\section{Introduction} %
\label{sec:introduction}
Data-driven science has produced massive datasets from high-throughput instruments, large simulations, and sensor networks, whose analysis requires substantial computational effort. Scientific workflows are a key abstraction for structuring these computations~\cite{vivas_trends_2024} and are implemented by scientists using Scientific Workflow Management Systems (SWMSs) such as Snakemake~\cite{molder_sustainable_2021}.

At scale, workflows comprise hundreds to thousands of jobs and run for hours to months~\cite{juve_characterizing_2013}. Especially long-running workflows can monopolize local infrastructures, as they require significant compute, storage, and networking resources, leading to contention among jobs and delayed results.

Given that research institutions can often access federated computing resources such as shared HPC or the cloud beyond their on-premises infrastructure, scientists should be able to bundle these resources for accelerated time-to-result while maintaining control over operational expenditures~\cite{wang_managing_2016, farahani_clusterless_2026, zhang_elastic_2024}. 
 
Our proposed lightweight method satisfies this requirement using the architecture depicted in Figure~\ref{fig:intro}. 
We assume a primary compute environment that serves as the default execution site, but whose limited resource capacity can delay results beyond the desired turnaround time. 
A secondary environment is available that can provide additional resources when necessary. 

Based on a user-defined time-to-result, SOU predicts job runtimes from historical executions, computes the makespan across clusters by simulating the execution, and chooses jobs for offloading via a configurable job selection criterion until the predicted makespan meets the target.
We contribute the Snakemake Offloading Utility (SOU), an offloading middleware implemented as an extension of Snakemake.\footnote{\url{https://github.com/dos-group/snakemake-offloader}}

\section{Approach}
\label{sec:approach}
\definecolor{taskA}{HTML}{88CCEE}\definecolor{taskB}{HTML}{CC6677}\definecolor{taskC}{HTML}{DDCC77}
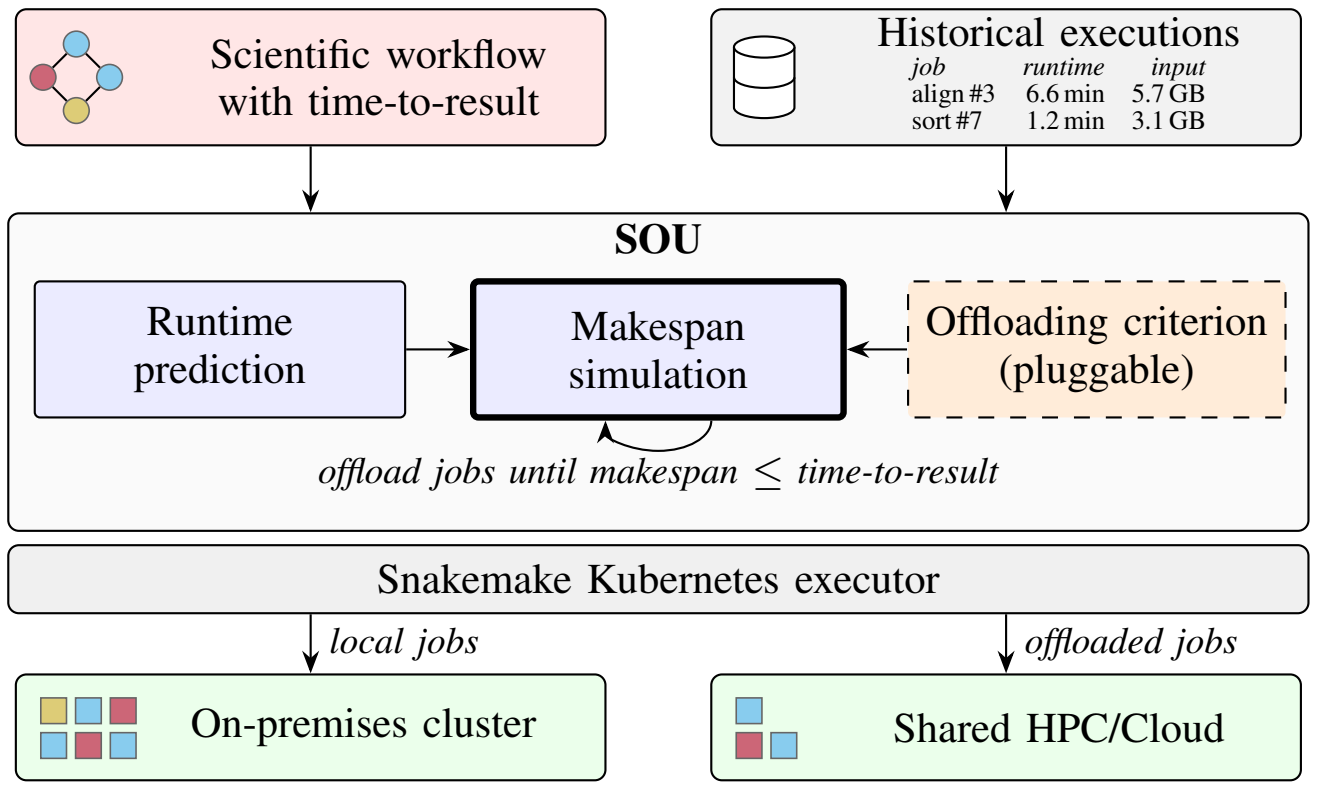
\begin{figure}[t]
\centering
\begin{tikzpicture}[
  font=\footnotesize, >={Stealth[length=1.5mm]},
  io/.style={draw, rounded corners=2pt, minimum width=3.9cm, minimum height=9mm, align=center},
  stp/.style={draw, rounded corners=1pt, fill=white, minimum width=2.45cm, minimum height=9mm, align=center},
  dot/.style={circle, fill=#1, draw=black!60, line width=0.3pt, inner sep=0pt, minimum size=1.7mm},
  job/.style={fill=#1, draw=black!60, line width=0.3pt, minimum size=1.7mm, inner sep=0pt}
]
\node[io, fill=red!10]  (wf)   at (2.0,4.4) {\hspace{9mm}Scientific workflow\\\hspace{9mm}with time-to-result};
\node[io, fill=gray!10] (hist) at (6.6,4.4) {};
\node[anchor=north, inner sep=1.5pt] at ($(hist.north)+(0.35,0)$) {Historical executions};
\node[anchor=south, inner sep=1pt, font=\tiny] at ($(hist.south)+(0.35,0.02)$) {%
  \setlength{\tabcolsep}{2.5pt}\renewcommand{\arraystretch}{0.85}%
  \begin{tabular}{lrr}
  \textit{job} & \textit{runtime} & \textit{input}\\
  align\,\#3 & 6.6\,min & 5.7\,GB\\
  sort\,\#7  & 1.2\,min & 3.1\,GB
  \end{tabular}};
\begin{scope}[shift={(0.45,4.4)}]
  \node[dot=taskA] (a) at (0,0.22) {};
  \node[dot=taskB] (b) at (-0.22,0) {}; \node[dot=taskA] (c) at (0.22,0) {};
  \node[dot=taskC] (d) at (0,-0.22) {};
  \draw (a)--(b) (a)--(c) (b)--(d) (c)--(d);
\end{scope}
\begin{scope}[shift={(5.0,4.4)}]
  \draw[fill=white] (-0.2,0.2) -- (-0.2,-0.2) arc[start angle=180, end angle=360, x radius=0.2, y radius=0.07] -- (0.2,0.2);
  \draw[fill=white] (0,0.2) ellipse[x radius=0.2, y radius=0.07];
  \draw (-0.2,0) arc[start angle=180, end angle=360, x radius=0.2, y radius=0.07];
\end{scope}

\node[draw, rounded corners=2pt, fill=gray!4, minimum width=8.6cm, minimum height=21mm] (sou) at (4.3,2.45) {};
\node[anchor=north, font=\footnotesize\bfseries, inner sep=2pt] at (sou.north) {SOU};
\node[stp, fill=blue!8]                (pred) at (1.4,2.6)  {Runtime\\prediction};
\node[stp, fill=blue!8, very thick]    (sim)  at (4.3,2.6)  {Makespan\\simulation};
\node[stp, fill=orange!15, dashed]     (crit) at (7.2,2.6)  {Offloading criterion\\(pluggable)};
\draw[->] (pred) -- (sim);
\draw[->] (crit) -- (sim);
\draw[->] (sim.south) ++(0.35,0) arc[start angle=0, end angle=-180, x radius=0.35, y radius=0.2];
\node[font=\scriptsize\itshape, anchor=north, inner sep=1pt] at (4.3,1.93) {offload jobs until makespan $\le$ time-to-result};

\node[draw, rounded corners=2pt, fill=gray!12, minimum width=8.6cm, minimum height=4.5mm, inner sep=1pt] (ex) at (4.3,1.08) {Snakemake Kubernetes executor};

\node[io, fill=green!8, minimum height=7mm] (c1) at (2.0,0.1) {};
\node[io, fill=green!8, minimum height=7mm] (c2) at (6.6,0.1) {};
\node at ($(c1.center)+(0.35,0)$) {On-premises cluster};
\node at ($(c2.center)+(0.35,0)$) {Shared HPC/Cloud};
\foreach \x/\y/\c in {0/0/taskA,1/0/taskB,2/0/taskA,0/1/taskC,1/1/taskA,2/1/taskB}
  \node[job=\c] at ($(0.3,-0.02)+(\x*0.23,\y*0.23)$) {};
\foreach \x/\y/\c in {0/0/taskB,1/0/taskA,0/1/taskA}
  \node[job=\c] at ($(4.9,-0.02)+(\x*0.23,\y*0.23)$) {};

\draw[->] (wf)   -- (wf |- sou.north);
\draw[->] (hist) -- (hist |- sou.north);
\draw[->] (c1 |- ex.south) -- node[font=\scriptsize\itshape, right] {local jobs} (c1);
\draw[->] (c2 |- ex.south) -- node[font=\scriptsize\itshape, right] {offloaded jobs} (c2);
\end{tikzpicture}
\caption{SOU overview: predicted job runtimes drive a makespan simulation in which a pluggable criterion selects jobs to offload until the time-to-result is met. Snakemake then dispatches all jobs to both clusters.}
\label{fig:intro}
\end{figure}

\paragraph{Workflow Makespan Prediction}
SOU operates by first predicting job runtimes from historical executions~\cite{bader_lotaru_2024, bader_sizey_2024, balis_evaluation_2023} to simulate the federated makespan prior to submission.
For each task, we collect the runtimes $\mathcal T$ of its historical jobs and their input size $x$. We define $x$ as the total size of the initial workflow inputs that a job and its ancestors consume, which we obtain by reconstructing the job DAG.
If $x$ and the runtime show a Pearson correlation of $\rho\geq0.8$, we fit a task-specific model with intercept $\beta_0$ and coefficient $\beta_1$, either by linear regression $t=\beta_0+\beta_1x$ or by Bayesian ridge regression $t\sim\mathcal N(\beta_0+\beta_1x,\sigma^2)$ to additionally capture uncertainty. Thus,
\[
\hat t_q(j)=
\begin{cases}
\mu_j+\Phi^{-1}(q)\,\sigma_j, & \rho\geq0.8,\\
\operatorname{median}(\mathcal T), & \text{otherwise}.
\end{cases}
\]
For the Bayesian model, $\mathcal N(\mu_j,\sigma_j^2)$ is the posterior predictive distribution, and quantiles $q>0.5$ give more conservative predictions that serve as a lever to meet the time-to-result with higher assurance~\cite{park_3sigma_2018}.

\paragraph{Heuristic Job Offloading Simulation}
\begin{algorithm}[t]
\caption{Job Offloading via Makespan Prediction}
\label{alg:offloading}
\small
\SetKwFunction{Sim}{Simulate}
\SetKwProg{Fn}{Function}{:}{}
\KwIn{jobs $J$, target makespan $D$, criterion $\mathcal{C}$}
\KwOut{offloaded jobs $J_\mathrm{off}$}
$J_\mathrm{off}\gets\emptyset$\;
$(\hat M, J_\mathrm{def})\gets\Sim{$J, J_\mathrm{off}$}$\;
\While{$\hat M > D$ \textbf{and} $J_\mathrm{def}\setminus J_\mathrm{off}\neq\emptyset$}{
  add the first job of $J_\mathrm{def}\setminus J_\mathrm{off}$ selected by $\mathcal{C}$ to $J_\mathrm{off}$\;
  $(\hat M, J_\mathrm{def})\gets\Sim{$J, J_\mathrm{off}$}$\;
}
\Return the $J_\mathrm{off}$ with the lowest $\hat M$ found\;
\BlankLine
\Fn{\Sim{$J, J_\mathrm{off}$}}{
  $\hat M\gets 0$;\ $J_\mathrm{def}\gets\emptyset$\;
  \While{unfinished jobs in $J$}{
    \ForEach{ready job $j$}{
      $c\gets$ secondary \textbf{if} $j\in J_\mathrm{off}$ \textbf{else} primary\;
      \lIf{resources $\mathbf r(j)$ are free on $c$}{run $j$ on $c$ for $\hat t_q(j)$}
      \lElse{defer $j$;\ $J_\mathrm{def}\gets J_\mathrm{def}\cup\{j\}$}
    }
    advance $\hat M$ to the next job completion\;
  }
  \Return $(\hat M, J_\mathrm{def})$\;
}
\end{algorithm}
SOU selects jobs for offloading by simulating the workflow execution~\cite{casanova_wrench_2020} with the predicted runtimes (Algorithm~\ref{alg:offloading}). It takes the jobs $J$, the time-to-result target $D$, and a selection criterion $\mathcal{C}$ and returns the set of jobs to offload, as a greedy alternative to searching all $2^{|J|}$ candidate sets.

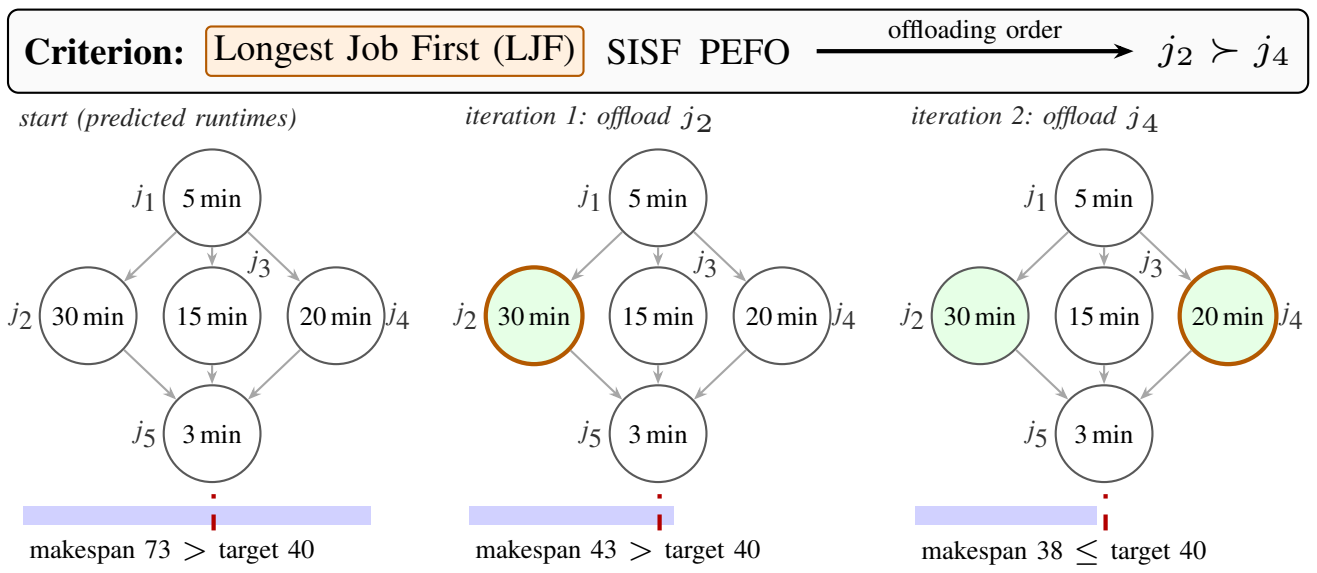
\begin{figure}[t]
\centering
\begin{tikzpicture}[
  font=\footnotesize, >={Stealth[length=1.3mm]},
  job/.style={circle, draw=gray!70!black, fill=white, minimum size=6.4mm, inner sep=0pt, font=\tiny},
  off/.style={fill=green!10},
  new/.style={draw=orange!70!black, thick},
  lab/.style={font=\tiny, inner sep=0.5pt, text=gray!40!black},
  edge/.style={->, gray!70, >={Stealth[length=0.9mm]}}
]
\newcommand{\snapdag}[4]{%
  \begin{scope}[shift={(#1,1.2)}]
    \node[job] (s) at (0,0.78) {5\,min};
    \node[job,#2] (a) at (-0.82,0) {30\,min};
    \node[job,#3] (b) at (0,0) {15\,min};
    \node[job,#4] (c) at (0.82,0) {20\,min};
    \node[job] (t) at (0,-0.78) {3\,min};
    \foreach \m in {a,b,c} {\draw[edge] (s) -- (\m); \draw[edge] (\m) -- (t);}
    \node[lab, anchor=east] at (s.west) {\textit{j}\textsubscript{1}};
    \node[lab, anchor=east] at (a.west) {\textit{j}\textsubscript{2}};
    \node[lab, anchor=south west] at (b.north east) {\textit{j}\textsubscript{3}};
    \node[lab, anchor=west] at (c.east) {\textit{j}\textsubscript{4}};
    \node[lab, anchor=east] at (t.west) {\textit{j}\textsubscript{5}};
  \end{scope}}
\newcommand{\mkbar}[3]{%
  \begin{scope}[shift={({#1-1.25},-0.12)}]
    \fill[blue!18] (0,-0.06) rectangle (#2,0.06);
    \draw[red!70!black, dashed, thick] (1.26,-0.1) -- (1.26,0.14);
    \node[font=\tiny, anchor=north west, inner sep=1pt, align=left] at (0,-0.12) {#3};
  \end{scope}}

\node[draw=black, rounded corners=2pt, fill=gray!4, minimum width=8.6cm, minimum height=5.5mm] (strat) at (4.3,2.95) {};
\node[anchor=west, font=\scriptsize, inner sep=3pt] (lbl) at (strat.west) {\textbf{Criterion:}};
\node[draw=orange!70!black, fill=orange!12, rounded corners=1pt, font=\scriptsize, inner sep=1.5pt, anchor=west] (ljf) at ($(lbl.east)+(0.02,0)$) {Longest Job First (LJF)};
\node[font=\scriptsize, text=black, anchor=west] (rest) at ($(ljf.east)+(0.02,0)$) {SISF\enspace PEFO};
\node[font=\scriptsize, anchor=east, inner sep=3pt] (ord) at (strat.east) {$j_2 \succ j_4$};
\draw[->, thick, black!60!black] ($(rest.east)+(0.05,0)$) -- node[font=\tiny, above, inner sep=1pt] {offloading order} ($(ord.west)+(-0.05,0)$);

\snapdag{1.35}{}{}{}
\snapdag{4.3}{off,new}{}{}
\snapdag{7.25}{off}{}{off,new}

\mkbar{1.35}{2.30}{makespan 73 $\scriptscriptstyle>$ target 40}
\mkbar{4.3}{1.35}{makespan 43 $\scriptscriptstyle>$ target 40}
\mkbar{7.25}{1.20}{makespan 38 $\scriptscriptstyle\le$ target 40}

\foreach \x/\t in {1.35/{start (predicted runtimes)}, 4.3/{iteration 1: offload $j_2$}, 7.25/{iteration 2: offload $j_4$}}
  \node[font=\tiny\itshape, text=gray!30!black, anchor=west] at (\x-1.4,2.5) {\t};
\end{tikzpicture}
\caption{Example: Job selection with LJF on a DAG annotated with predicted runtimes. In the simulation, the primary cluster runs one job at a time, while offloaded jobs (green) run in parallel on the secondary cluster. In each iteration, SOU offloads the longest remaining job and re-simulates the makespan until it meets the time-to-result target.}
\label{fig:approach}
\end{figure}

Starting without offloading, it simulates the workflow once (lines 1--2). As long as the predicted makespan $\hat M$ exceeds $D$, it selects one more job by $\mathcal{C}$, adds it to $J_\mathrm{off}$, and re-simulates with this job on the secondary cluster (lines 3--5).
\emph{Longest Job First} (LJF) selects the job with the longest predicted runtime, as long-running jobs best amortize offloading overheads such as data transfer.
As illustrated in Figure~\ref{fig:approach}, LJF first offloads $j_2$ (30\,min), which lowers the predicted makespan from 73 to 43\,min. As this exceeds the 40\,min target, it offloads the next-longest job ($j_4$, 20\,min) and reaches 38\,min. \emph{Smallest Input Size First} (SISF) selects the job with the smallest input size $x$ and targets settings where offloading cost grows with data volume. Further criteria can be implemented.
In contrast, \emph{Primary Environment Fully Occupied} (PEFO) naively offloads jobs whenever the primary cluster is saturated.

To predict the makespan of each selection, \code{Simulate} advances jobs by their predicted runtimes, running jobs in $J_\mathrm{off}$ on the secondary and all other jobs on the primary cluster (lines 11--12). A job whose resources $\mathbf r(j)$ are not free on its cluster waits and is recorded in $J_\mathrm{def}$ (line 13). The function returns $\hat M$ and $J_\mathrm{def}$ (line 15). Candidates for the next selection are those that had to wait for resources in the previous simulation, $J_\mathrm{def}\setminus J_\mathrm{off}$. Once $D$ is met or no candidate remains, SOU returns the configuration with the lowest predicted makespan (line 6).

\section{Evaluation}
\label{sec:evaluation}
\subsection{Experimental Setup}
\label{subsec:experimental-setup}

We evaluate our approach using two real-world bioinformatics workflows: \textit{rnaseq-star-deseq2}\footnote{\url{https://github.com/snakemake-workflows/rna-seq-star-deseq2}}, which aligns RNA sequencing reads and computes differential gene expression (135 jobs), and \textit{stained glass}\footnote{\url{https://github.com/mrvollger/StainedGlass}}, which computes sequence-identity heatmaps of genome assemblies (44 jobs). Per workflow, we run PEFO as baseline and LJF and SISF with two time-to-result targets each (310 and 250\,min for rnaseq-star-deseq2, 75 and 65\,min for stained glass), where for stained glass LJF and SISF select the same jobs due to its DAG structure.

Table~\ref{tab:results} reports offloaded jobs, prediction error (PE), and makespan and cost changes relative to PEFO. As the training data showed little runtime variance, we used linear regression instead of the Bayesian model to obtain runtime predictions.

Costs are derived from the runtime and requested vCPUs, memory, and ephemeral storage of each offloaded job, priced at on-demand Google Kubernetes Engine (GKE) Autopilot rates\footnote{\url{https://cloud.google.com/kubernetes-engine/pricing}} as a reference for a commercial secondary environment.

We use two Kubernetes clusters, each with two nodes (AMD EPYC 7282, 32 threads, 125 GiB RAM, 3.5 TB SSD), connected at 5 Gbit/s to emulate geo-distributed links.

\subsection{Experimental Results}
\label{subsec:experimental-results}
Our model predicts the makespan of both workflows with a MAPE of 5.9\,\% for LJF and SISF. LJF deviates by at most 2.8\,\%, whereas SISF overestimates the makespan of rnaseq-star-deseq2 by 10.7\,\% and 16.9\,\%.
Overestimation is uncritical for the time-to-result, as both SISF runs still finish 35 and 37\,min early. Underestimation is not, as LJF with the 250\,min target of rnaseq-star-deseq2 misses it by 6\,min at a prediction error of only $-2.5$\,\%. All other experiments meet their target.

\begin{figure}[t]
    \centering
    \includegraphics[width=\columnwidth]{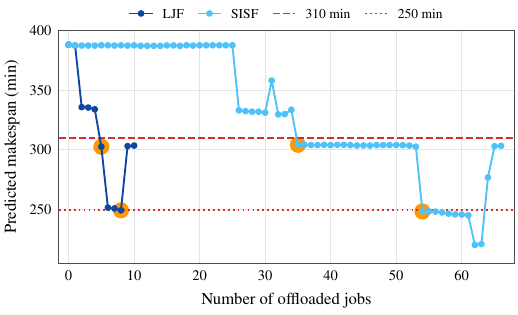}
    \caption{Predicted makespan after each offloading step for rnaseq-star-deseq2. Circles mark the job sets selected for each time-to-result target.}
    \label{fig:makespan-offloading-dependence}
\end{figure}

Trading speed for cost, LJF and SISF reduce the offloading cost by 40.6\,\% compared to PEFO at a 14.8\,\% longer makespan.
For the 310\,min target of rnaseq-star-deseq2, LJF offloads only five jobs and lowers the cost from \$5.58 to \$2.07. 
As Figure~\ref{fig:makespan-offloading-dependence} shows, offloading the longest jobs first lowers the predicted makespan right away. SISF first offloads jobs with small inputs, so its prediction stays nearly constant for the first 25 jobs and it needs 35 jobs for the same target. Still, SISF is cheaper than LJF, as cost depends on the runtime and resources of the offloaded jobs rather than their number. With the 250\,min target, SISF even outperforms PEFO in both makespan and cost.

\begin{table}[t]
\caption{Makespan prediction error (PE) and change in median makespan ($\Delta$M) and offloading cost ($\Delta$C) relative to PEFO (\checkmark/$\times$: time-to-result met/missed).}
\label{tab:results}
\centering
\footnotesize
\setlength{\tabcolsep}{3pt}
\begin{tabular}{llrrrr}
\hline
\textbf{Workflow} & \textbf{Criterion ($C$)} & $|J_\mathrm{off}|$ & \textbf{PE} & $\Delta$\textbf{M} & $\Delta$\textbf{C} \\
\hline
rnaseq-star- & LJF (310\,min) \checkmark & 5 & +2.8\,\% & +29.8\,\% & $-$62.8\,\% \\
deseq2 & LJF (250\,min) $\times$ & 8 & $-$2.5\,\% & +12.7\,\% & $-$30.0\,\% \\
 & SISF (310\,min) \checkmark & 35 & +10.7\,\% & +21.2\,\% & $-$65.0\,\% \\
 & SISF (250\,min) \checkmark & 54 & +16.9\,\% & $-$6.3\,\% & $-$3.1\,\% \\
stained glass & LJF/SISF (75\,min) \checkmark & 2 & $-$0.2\,\% & +28.5\,\% & $-$70.4\,\% \\
 & LJF/SISF (65\,min) \checkmark & 6 & $-$2.3\,\% & +8.7\,\% & $-$20.4\,\% \\
\hline
\end{tabular}
\end{table}

Overall, our results show that simulating the makespan before execution lets SOU offload only as many jobs as a given turnaround time requires. Although most targets are met, the single miss occurs when the predicted makespan lies very close to the target. The time-to-result should therefore be understood as a soft constraint, as SOU selects an offloading set that is predicted, but not guaranteed, to meet it. Higher quantiles of the Bayesian model can increase this assurance when the historical data shows sufficient runtime variance. 

Moreover, offloading additional jobs does not always shorten the predicted makespan further (Figure~\ref{fig:makespan-offloading-dependence}), which shows that the choice of jobs matters more than their count. 

Remaining prediction errors mainly stem from resource contention between concurrent jobs, which makes runtimes less predictable. In addition, tasks whose runtime does not correlate with input size fall back to their median runtime, and the simulation does not yet model failed jobs and their retries.

\section{Conclusion}
\label{sec:conclusion}
This paper presented SOU, a Snakemake extension that offloads workflow jobs across clusters by combining regression-based runtime prediction with workflow simulation to meet a user-defined time-to-result. Our evaluation on two bioinformatics workflows demonstrated the feasibility of this approach. Future work will re-evaluate offloading decisions at runtime~\cite{da_silva_online_2015, hilman_task_2018}, support heterogeneous clusters~\cite{bader_lotaru_2024}, and consider network, energy, and CO\textsubscript{2} metrics.

\section*{Acknowledgments}
Funded by the Deutsche Forschungsgemeinschaft (DFG, German Research Foundation) as FONDA (Project 414984028, SFB 1404). Claude (Anthropic) assisted with figures, plots, and text polishing, all revised by the authors.

\bibliographystyle{IEEEtran}
\bibliography{bibliography}

\end{document}